%% file: main.tex
\documentclass[letterpaper, 10 pt, conference]{ieeeconf}  % Comment this line out if you need a4paper

\IEEEoverridecommandlockouts                              % This command is only needed if 

\usepackage{algorithmic}
\usepackage{graphicx}
\usepackage{textcomp}
\usepackage{xcolor}
\usepackage{graphics} % for pdf, bitmapped graphics files Note: Load first graphics and then epstopdf
\usepackage[outdir=./plots/]{epstopdf}

\usepackage{pgfplots}
\pgfplotsset{compat=newest}
 \usetikzlibrary{plotmarks}
 \usetikzlibrary{arrows.meta}
 \usepgfplotslibrary{patchplots}
 \usepackage{grffile}
\usepackage{tikz}
\usetikzlibrary{shapes, fit, decorations.markings, matrix, positioning, fit, spy, patterns, shadows, calc, backgrounds, arrows.meta,spy}
\usepackage[american]{circuitikz} 
\definecolor{node_colour}{HTML}{CFF0FC}
\definecolor{darkgreen}{HTML}{91C985}
\definecolor{mustard}{RGB}{7,194,201} 
\tikzstyle{place}=[circle,dashed, draw=black!50, thick,  inner sep=0pt,minimum size=15mm]
\tikzstyle{connection}=[circle,fill=black,inner sep=1.5pt]
\tikzstyle{vertex1}=[scale=1,draw,thick, circle,fill=node_colour,inner sep =5pt]
\tikzstyle{block} = [draw, thick, rectangle, 
    minimum height=4em, minimum width=2em]
\tikzstyle{block2} = [draw, thick, rectangle, 
    minimum height=4em, minimum width=4em]

\tikzstyle{sum} = [draw,thick, circle, node distance=1cm,minimum size=1.5em]
\tikzstyle{input} = [coordinate]
\tikzstyle{output} = [coordinate]
\tikzstyle{pinstyle} = [pin edge={to-,thin,black}]

\usepackage[font=footnotesize,caption=false]{subfig}
\usepgfplotslibrary{fillbetween}

\usepackage{mathtools} % assumes amsmath package installed
\usepackage{amsmath,amssymb,amsfonts}
\usepackage{amsthm}
\usepackage{mathdots}
\usepackage{commath}
\usepackage{mathrsfs}
\usepackage{bbm}
\usepackage{dsfont}

\def\BibTeX{{\rm B\kern-.05em{\sc i\kern-.025em b}\kern-.08em
    T\kern-.1667em\lower.7ex\hbox{E}\kern-.125emX}}
    
\newtheorem{theorem}{Theorem}%[section]
\newtheorem{corollary}{Corollary}

\newtheorem{assumption}{Assumption}

\theoremstyle{definition} 
\newtheorem{definition}{Definition}%[section]
\theoremstyle{remark}
\newtheorem{remark}{Remark}

\newcommand{\ts}[1]{{\textnormal{#1}}}

\newcommand{\ie}{\emph{i.e.,}\ }

\newcommand{\eg}{\emph{e.g.,}\ }

\newcommand{\mc}{\mathcal}

\newcommand{\mbb}{\mathbb}

\newcommand\st{\colon~}

\usepackage{cite}
\title{ \LARGE \bf Barrier Control for Current and Frequency Limitation of Grid-Following Inverters under Grid Disturbances}
\author{Grigoris Michos and Christos K. Verginis% <-this % stops a space
\thanks{This research was funded by CETPartnership, the Clean Energy Transition Partnership under the 2024 joint call for research proposals, co-funded by the European Commission (GA N\textdegree 101069750) and Swedish Energy Agency (SWEA). Grigoris Michos and Christos K. Verginis are with the Department of Electrical Engineering, Division of Signals and Systems, Uppsala University, Sweden. {\tt\small (e-mail: grigorios.michos@angstrom.uu.se, christos.verginis@angstrom.uu.se}}%
}

\begin{document}
\maketitle

\begin{abstract}
This paper presents a barrier control design for grid-following inverters with unknown local bus dynamics. Specifically, the proposed control scheme utilizes reciprocal barrier functions to introduce frequency and current state constraints, thus providing safety against current surges and loss of synchronization during abnormal operating conditions. In order to broaden the range of applications, the proposed analysis utilizes Caratheodory-type arguments to allow for instances where the PCC voltage is not differentiable, \eg during abrupt voltage sags or phase jumps. It is analytically proven that the proposed control scheme guarantees boundedness of the closed-loop frequency/current trajectories, and the respective dynamics are practically input-to-state stable, w.r.t. the exogenous signals. The established theoretical results are demonstrated in simulation scenarios involving grid faults, where the robustness of the proposed control system is compared against the industry standard control techniques.
\end{abstract}

\section{Introduction}
Over the past decade, the share of renewable energy sources (RES) in power systems has grown rapidly, a change driven by decarbonization targets and declining technology costs. Unlike conventional synchronous generators, RES are interfaced to the power grid through power electronic converters. The increasing penetration of RES units progressively displaces synchronous machines that have traditionally provided inertia, short-circuit strength, and voltage support to the power grid \cite{Dorfler2023}. As a consequence, the voltage at each local bus is becoming considerably volatile. Specifically, the intermittent and fluctuating power injections of renewable sources, together with faults, switching events, and harmonic distortion introduced by nonlinear loads and/or other converters, cause frequent and significant deviations of the bus voltage in magnitude, phase, and frequency \cite{Gao2024,Chand2025}. Since grid-following (GFL) inverters rely on measurements of this voltage to synchronize with the grid and regulate their power injection, its volatility directly challenges their reliable operation.

GFL voltage source converters (VSCs) are, currently, the predominant interface of renewable generation to the power grid, and they rely on a phase-locked loop (PLL) to synchronize with the voltage at the point of common coupling (PCC) and on inner current loops to inject the desired power. In weak grids and during abnormal operating conditions, the PCC voltage can deviate significantly from its nominal behavior, driving the PLL and current dynamics far from their operating point \cite{Gong2022,Ding2025}. Under such conditions, conventional linear controllers offer no a-priori guarantee that the converter currents remain within their admissible limits, which may lead to enabling overcurrent protection mechanisms or loss of synchronization \cite{Gao2024,Papangelis2018,Dorfler2023}. Many studies have focused on the effect of unknown volatile PCC dynamics, either caused by low grid strength or by unknown neighbouring current injections. Specifically, in weak grid conditions, the authors of \cite{Wen2016} show that PLL behaves as a negative resistance in the current control loop, an effect introduced by the coupling between the local injected current and the PCC voltage. To study this effect, many small-signal approaches have been proposed. The authors of \cite{Liu2024b} proposed an adaptive control scheme that adjusts the control loops based on the local short-circuit-ratio (SCR). Information about grid impedance was also used in \cite{Chand2025} to counteract the destabilizing effect of PCC voltage variations. However, in practice, information on SCR is not continuously available, while techniques like impedance scans provide a large range of estimated grid parameters, an uncertainty that has not been analytically investigated \cite{GomesGuerreiro2025}. 

In addition to the aforementioned problems, linearization-based approximations can become invalid during large transients, necessitating the investigation of the dynamics in a large signal sense. The approach in \cite{Pin2023} outlines PLL designs that provide synchronization results in a global sense and are robust to measurement perturbations and phase-noise. Similarly, global synchronization results are provided in \cite{Ahmed2020}, where the authors propose an observer to track grid frequency deviations from the nominal value. Nevertheless, the majority of the results focus on transient robustness of the PLL design, while omitting the effect on the inner current control loops. 

Current-limitation is commonly viewed as an isolated control objective \cite{Zhong2017}, where, in most cases, it is enforced through saturation schemes on the reference value. As a result, this methodology provides no guarantees during transient behaviour. Furthermore, in many cases, the use of saturation elements has been shown to lead to closed-loop instability \cite{Papangelis2018,Fan2022,Bottrell2014}. Other methodologies that enforce state constraints include Model-Predictive-Control approaches \cite{Andrew2022,Michos2024a,Michos2022a}, which however rely on an accurate system model and impose a large computational load. Providing current/frequency confinement both during transients and steady-state performance is viewed as a vital property to deal with grid disturbances, especially when considering the progressive decrease of power grid system inertia \cite{Baeckeland2024}.

Control barrier functions (CBFs) constitute an attractive method to incorporate system constraints in the control-design process. This concept has been recently gaining attention in applications of power systems, ranging from Quadratic-Programming (QP) based implementations \cite{Kundu2019,Pokharel2026}, to voltage-limitation strategies \cite{Michos2026b,Michos2026a}. These studies indicate how application of CBFs to power systems is not straightforward, and requires deep understanding of the underline dynamics. Despite being a promising subject, this research direction still remains a relatively unexplored topic.

This paper addresses the state boundedness problem for GFL VSCs with PLL and inner current dynamics. Employing tools from reciprocal barrier function approaches \cite{Verginis2024b,Michos2026}, we propose a nonlinear control design based on prescribed error bounds (funnels), which guarantees that the frequency and current tracking errors remain within user-defined limits at all times. Furthermore, we show that the closed-loop tracking errors are practically input-to-state stable with respect to the PCC voltage and its respective rate of change. Contrary to QP-based approaches \cite{Kundu2019,Pokharel2026}, the reciprocal function is directly incorporated into the proposed nonlinear control law, avoiding the heavy computational load of solving an optimization problem online. Furthermore, as opposed to \cite{Liu2024a,Chand2025}, the proposed approach provides robustness without requiring estimates of the grid impedance, and, in contrast to \cite{Zhong2017,Pin2023}, we simultaneously address the problems of frequency and current limitation. Finally, as opposed to local stability approximations \cite{Gao2024,Li2022a,Liu2024b,Gong2022}, we prove practical ISS of the tracking errors, with prescribed performance guarantees. 

The paper is structured as follows. Section \ref{sec:Prob_Form} formally introduces the investigated problem, Section \ref{sec:Prop_Control} formulates the proposed Barrier Control, and Section \ref{sec:Main_R} includes the main results of the paper. Then, Sections \ref{sec:Sims} and \ref{sec:Concl} provides simulation results and concluding remarks respectively.
\section{Preliminaries}

\begin{definition}
For a measurable $u:[0,\infty)\to\mathbb{R}^m$, let $\|u\|_{[0,t]}:=\operatorname*{ess\,sup}_{s\in[0,t]}|u(s)|$ and $\|u\|_\infty:=\operatorname*{ess\,sup}_{s\ge0}|u(s)|$, where $|\cdot|$ is the Euclidean norm. Then, $\mathcal{L}_\infty^m$ denotes the set of such $u$ with $\|u\|_\infty<\infty$.
\end{definition}
In order to establish the necessary results, we define the property of practical input-to-state stability, adapted from \cite{JIANG1994,Mironchenko2019}. 
\begin{definition}[Practical input-to-State Stability]\label{def:pISS}
Consider the system
\begin{equation}\label{eq:gen_sys}
  \dot x = f(x,u),
\end{equation}
with state $ x\in\mbb{R}^n$ and input $u\in \mc{L}_\infty^m$, and $f:\mathbb{R}^n\times\mathbb{R}^m\to\mathbb{R}^n$ continuous and locally Lipschitz. The solutions of (\ref{eq:gen_sys}) are understood in the sense of Caratheodory. 

The system (\ref{eq:gen_sys}) is \emph{practically input-to-state stable} (p-ISS) with respect to $u$ if there exist $\beta\in\mc{KL}$, $\gamma\in\mc{K}$ and a constant $c\ge0$ such that, for every initial condition $x(0)$ and every input $u\in\mc{L}_\infty^m$, the solution of (\ref{eq:gen_sys}) exists for all $t \geq 0$ and satisfies
\begin{equation}\label{eq:pISS_def}
  |x(t)|\le\beta\big(|x(0)|,t\big)+\gamma\big(\|u\|_{[0,t]}\big)+c,  \quad \forall t \geq 0 .
\end{equation}
If \eqref{eq:pISS_def} holds with $c=0$, system \eqref{eq:gen_sys} is \emph{input-to-state stable} (ISS) \cite{Sontag1995a} with respect to $u$.
\end{definition}

\section{Problem Formulation}\label{sec:Prob_Form}
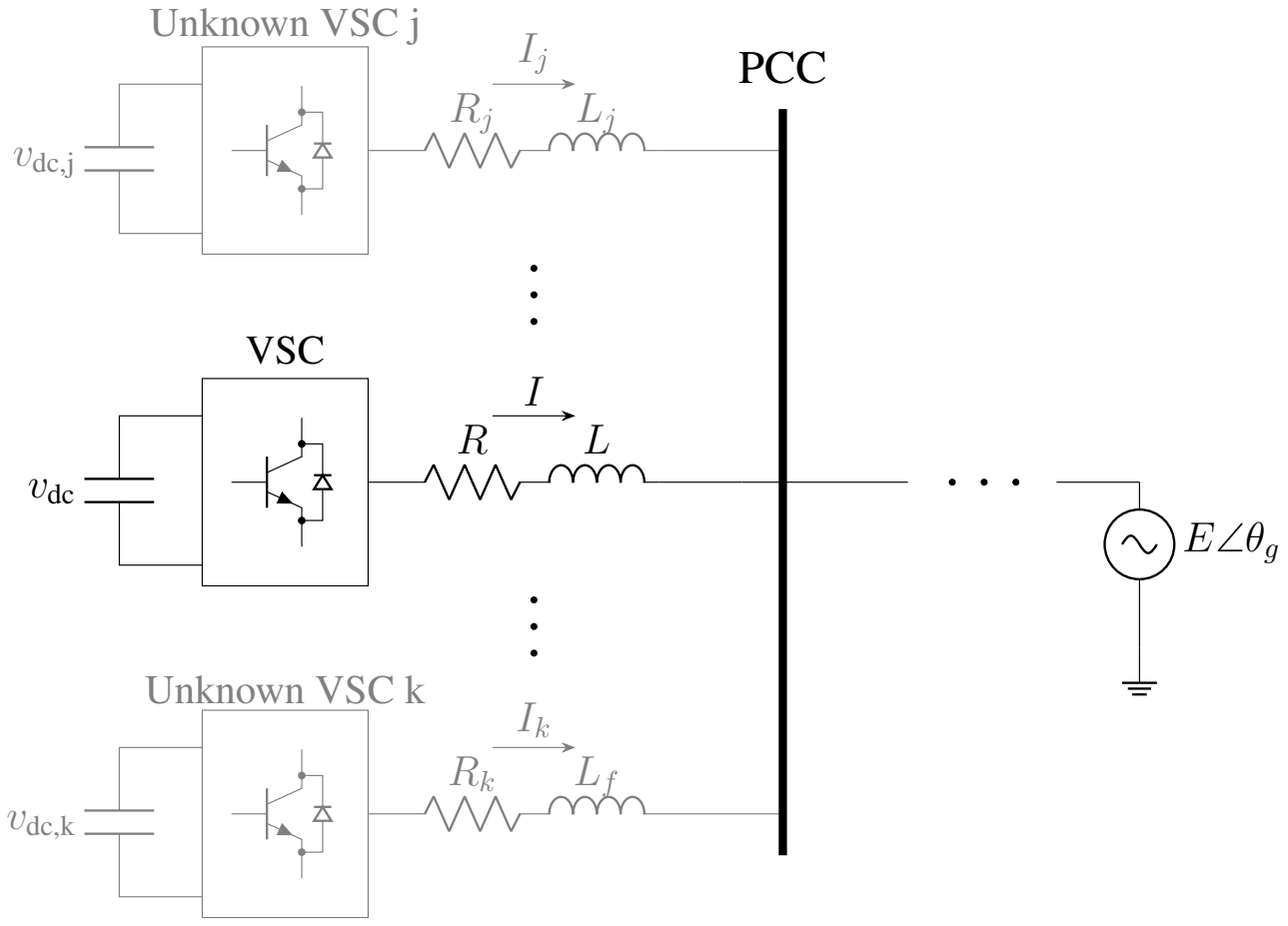
\begin{figure}[t]
	\centering
	\resizebox{\columnwidth}{!}{%
		\input{./plots/VSC_3_phase.tikz}
	}
	\caption{One phase equivalent circuit diagram of VSC connected to local bus, with unknown neighbour injections.}
	\label{fig_VSC}
\end{figure}
We consider the synchronization and regulation problem of a grid-connected VSC, Fig.~\ref{fig_VSC}, subject to operational safety constraints. The system model is derived in $d-q$ coordinates utilizing the Clarke-Park transformation \cite{Bose2002}
\begin{subequations}
\label{eq:open_loop_model}
\begin{align}
\frac{d\delta(t)}{dt} &= \omega(t) - \omega_{nom} \\
L\frac{d I_d(t)}{dt} & = - R I_d(t) - \omega(t) L I_q(t) - v_{pcc,d}(t) - v_d(t) \\ 
L\frac{d I_q(t)}{dt} & = - R I_q(t) + \omega(t) L I_d(t) - v_{pcc,q}(t) - v_q(t)
\end{align}
\end{subequations}
where $L,R \in \mbb{R}_{>0}$ are the parameters of the output filter, $\omega_{nom} \in \mbb{R}$ is the grid nominal frequency, $\delta$ is the angle difference between the local and nominal reference frames, $(\omega, I_d, I_q) \in \mbb{R}^3$ are the controller states and $(v_d,v_q) \in \mbb{R}^2$ is the VSC modulated voltage acting as the control input. Furthermore, $(v_{pcc,d},v_{pcc,q}) \in \mbb{R}^2$ is the PCC voltage, and is considered as an exogenous input to the control system. We purposely avoid modelling the PCC voltage dynamics, in order to allow for a generalization of the approach, \eg when considering other RES injecting unknown currents into the same local bus, or when considering faults that alter the line grid impedance. The aim of the proposed control design is to ensure safety during grid synchronization, and to guarantee boundedness of the state trajectories in predefined safety sets. Specifically, the control objectives are formulated as follows:
%
%\subsection{Control Objectives}\label{sec:control_obj}
\begin{itemize}
  \item Guarantee boundedness of the control states $(\omega,I_d, I_q)$ in predefined ``safety" compact sets. 
\item Ensure stability of the closed-loop system with respect to the exogenous input $v_{pcc}$ and its respective unknown time variations $\dot{v}_{pcc}$.
\end{itemize}
\section{Proposed Control Law}\label{sec:Prop_Control}

In order to satisfy the control objectives, we formulate a control barrier function control law. Specifically, the proposed formulation utilizes the properties of reciprocal barrier functions to ensure boundedness of the state trajectories in predefined sets. The advantage of this formulation is the transformation of the contained control problem to an unconstrained existence problem. In this study, we are interested in the control design in a device level, and specifically focusing on PLL and inner control loops. To this end, we consider that the outer control loops operate in different time scales, where the provided references $I_{d,ref}, I_{q,ref} \in \mbb{R}$ are viewed as piece-wise constant signals from the perspective of PLL and inner control loops.
Therefore, the design of outer control loops falls beyond the scope of this study, and we focus on the properties of the PLL and inner control loop states.

First, we define the respective tracking and normalised tracking errors
\begin{subequations}
\label{eq:errors}
\begin{align}
e_{\omega} = \omega - \omega_{ref}, \ \xi_{\omega} = \frac{e_{\omega}}{\rho_{\omega}} \\ 
e_{d} = I_d - I_{d,ref}, \ \xi_{d} = \frac{e_{d}}{\rho_{d}} \\ 
e_{q} = I_q - I_{q,ref}, \ \xi_{q} = \frac{e_{q}}{\rho_{q}} 
\end{align}
\end{subequations}
where $\rho_i>0, \ i \in \{ \omega,d,q\}$ is a constant normalization term. In addition, 
\begin{subequations}\label{eq:omega_ref}
\begin{align}
\omega_{ref}(t) &= \omega_{nom} - M(t) - k_{p} v_{pcc,q}(t),  \\ 
\frac{dM}{dt} &= k_I v_{q,pcc}(t) .
\end{align}
\end{subequations}
Then, consider the state error transformation $\chi \st (-1,1) \to \mbb{R}$, with $\chi(*) = \frac{1}{2}\ln \left(\frac{1+*}{1-*}\right)$, and inverse $\chi^{-1} \st \mbb{R} \to (-1,1)$ given by $\chi^{-1}(*) = \tanh (*)$. Then, we also define the partial derivative of each respective transformations as
\begin{equation}\label{eq:J_T}
	 J_T(\xi_*)  \coloneqq \frac{\partial \chi(\xi_*) }{\partial \xi_*} = \frac{1}{1-\xi_*^2}
\end{equation}
Considering the above, the proposed control scheme takes the form
\begin{subequations}\label{eq:control_1}
\begin{align}
\frac{d\omega}{dt} &= - k_{\omega} \chi(\xi_{\omega}), \\ 
v_d &= - k_d \chi(\xi_d), \\
v_q &= - k_q \chi(\xi_q), 
\end{align}
\end{subequations}
Observe that the proposed formulation ensures synchronization with the grid frequency at steady state by regulating $v_{pcc,q}$ to zero. Furthermore, both $v_{pcc}(t)$ and the integrator $M(t)$ are treated as unknown, but measured, external input signals to the control system. We invoke the following assumption on the properties of the external signals.
\begin{assumption}\label{ass:pcc}
The signal $v_{pcc,q} \st [0,\infty)\to\mathbb{R}$ is absolutely continuous. In addition, $v_{pcc,d},\,v_{pcc,q},\,\dot v_{pcc,q}$ are essentially bounded, \ie $v_{pcc,d},\,v_{pcc,q},\,\dot v_{pcc,q} \in\mathcal{L}_\infty$. Moreover, there exists $\bar M \geq 0$ such that
\begin{equation}
\Big| M(0)+k_I\!\int_0^t v_{pcc,q}(s)\,ds \Big| \le \bar M
\quad \forall t\ge 0 .
\end{equation}
\end{assumption}
Since $\dot{v}_{pcc,q}$ and $v_{pcc,d}$ are only essentially bounded, the closed loop trajectories are understood in the sense of Caratheodory; a solution on $[0,T)$ is an absolutely continuous function satisfying the integral form of the closed-loop dynamics. In practice, considering a Caratheodory solution allows for the consideration of instances where the PCC voltage signal is not differentiable, enabling the generalization of the analysis in different scenarios such as grid phase step jumps due to line disconnections, or voltage sags following a fault. 

\begin{remark}[On the bound on $M$]
Since $\dot M = k_I v_{pcc,q}$, the second condition in Assumption~\ref{ass:pcc} states that the PLL integrator state remains bounded. Equivalently, the PLL frequency offset $\omega_{ref}-\omega_{nom}=-M-k_{p}v_{pcc,q}$ remains bounded. This is physically relevant when the PLL operates within the frequency range of the grid and is not driven into persistent windup. The condition is violated only if $v_{pcc,q}$ carries a persistent nonzero mean, as in the case of a constant measurement offset. This cannot occur in a PLL that locks to the grid, since locking drives $v_{pcc,q}$ towards zero.

\textbf{Example:} Consider a grid with frequency $\omega_g\neq\omega_{nom}$, so that the PLL must settle at $\omega=\omega_g$. Let $\hat{\xi},\hat{M},\hat{v}_{pcc}$ denote the respective equilibrium values. At steady state $\hat{\xi}_\omega=0$ and $\hat{v}_{pcc,q}=0$, which by (\ref{eq:omega_ref}) requires $\hat{M}=\omega_{nom}-\omega_g$, with $\omega_g$ the true grid frequency. After the step, $v_{pcc,q}$ is a decaying transient that vanishes as the PLL relocks, so $\int_0^t v_{pcc,q}\,ds$ converges to a finite limit and $M(t)\to \hat{M}$. Hence $|M(t)|\le \bar{M} $ holds for all $t \geq 0$, with $\bar M$ determined by $\left|\hat{M}\right|=\left|\omega_{nom}-\omega_g \right|$ plus the transient overshoot. 
\end{remark}
% Likewise, for unbalance or harmonic distortion, $v_{pcc,q}$ contains zero-mean oscillations at frequency $\omega_h$ and amplitude $a_h$, so that $|\int_0^t v_{pcc,q}\,ds|\le a_h/\omega_h$.

\section{Main Results}\label{sec:Main_R}

In this section, we prove the existence of an invariant set under the solution of the tracking error dynamics and establish results in regards to the stability properties of the closed-loop system. First, we define the funnel set 
%a
\begin{multline}
	\mc{N}(t) \coloneqq \Big\{ \omega, I_d, I_q \in \mbb{R}^3 \st |\omega-\omega_{ref}(t)| < \rho_{\omega}, \\
	|I_d| < I_{d,ref} + \rho_d, \ |I_q| < I_{q,ref} + \rho_q    \Big\},
	\label{eq_set_N}
\end{multline}
or equivalently $\omega,I_d, I_q \in \mc{N}(t)$ imply $\left(\xi_{\omega}, \xi_d, \xi_q\right) \in \mc{O} \coloneqq \left(-1,1\right)^3$. Furthermore, we define the frequency offset,
\begin{equation}
  \Delta \omega \coloneqq \omega_{nom} - \omega_{ref} = - M - k_{p}v_{pcc,q}.
\end{equation}
The main result of this paper is shown next.
\begin{theorem}
Consider the closed-loop dynamics resulting by employing (\ref{eq:control_1}) in (\ref{eq:open_loop_model}). If $\left( \omega(0), I_d(0), I_q (0) \right) \in \mc{N}(0)$, then, for any constant $\bar{I}_{d,ref}, \bar{I}_{q,ref}$, it holds that:
\begin{itemize}
\item The set $\mc{N}(t)$ is forward invariant under the solution of the closed-loop dynamics.
\item The closed-loop tracking errors are practically input-to-state stable w.r.t. the external input $u = (v_{pcc,d},v_{pcc,q}, \dot{v}_{pcc,q}, \Delta \omega)$.
\end{itemize}  
\end{theorem}
\begin{proof}

The proof will be split in two parts, each focusing on the respective theorem statement.

\emph{\textbf{Existence of solutions and boundedness}}

Consider the open set $\mc{O} \coloneqq (-1,1)^3$. Note that $\mc{O} \neq \varnothing$, since $\left(\xi_{d}(0), \xi_q(0), \ \xi_{\omega}(0)\right) \in \mc{O}$, and the error dynamics take the form $\dot{\xi} = F(\xi,t)$. By Assumption \ref{ass:pcc}, $F(\xi,\cdot)$ is measurable for each $\xi \in \mc{O}$ and $F(\cdot,t)$ is locally Lipschitz continuous on $\mc{O}$. In addition, since we only allow for essentially bounded external inputs, $F(\xi,t)$ is also locally integrable. Therefore, by \cite[Thm 54]{Sontag2013}, we can conclude the existence of a unique maximal Caratheodory solution $\left(\xi_{d}, \xi_q, \ \xi_{\omega}\right) \st [0,t_{\max}) \to \mc{O}$ that remains in $\mc{O}$ for all $t \in [0,t_{\max})$, where $t_{\max}$ is some positive constant. What remains is to show that $t_{\max} = \infty$. Let 
\begin{subequations}
\begin{align}
V_{\omega} &= \rho_{\omega} \frac{1}{2} \norm{\chi(\xi_\omega)}^2 , \\
V_d &= \rho_{d} L\frac{1}{2} \norm{\chi(\xi_d)}^2, \\ 
V_q &= \rho_{q} L \frac{1}{2} \norm{\chi(\xi_q)}^2,
\end{align}
\end{subequations}
with respective time derivatives  
\begin{subequations}
\begin{align}
\dot{V}_{\omega} &= \chi(\xi_\omega) J_T(\xi_{\omega})\dot{e}_{\omega}, \\
\dot{V}_d &= \chi(\xi_d) L J_T(\xi_{d})\dot{e}_{d}, \\ 
\dot{V}_q &= \chi(\xi_q) L J_T(\xi_{q})\dot{e}_{q},
\end{align}
\end{subequations}
Substituting for the dynamics yields
\begin{subequations}\label{eq:dot_V}
\begin{align}
\frac{\dot{V}}{J_T(\xi_\omega)} &= -k_{\omega} \chi(\xi_\omega)^2 + \chi(\xi_{\omega}) \left( k_I v_{pcc,q} + k_{p}\dot{v}_{pcc,q} \right), \\ 
\frac{\dot{V}_d}{J_T(\xi_d)} &= -k_d \chi(\xi_d)^2 + \chi(\xi_d) \left( -R I_d + \omega L I_q - v_{pcc,d} \right), \\ 
\frac{\dot{V}_q}{J_T(\xi_q)} &= -k_q \chi(\xi_q)^2 + \chi(\xi_q) \left( -R I_q - \omega L I_d - v_{pcc,q} \right).
\end{align}
\end{subequations}
where, by Assumption \ref{ass:pcc}, $v_{pcc,d},v_{pcc,q}$, and $\dot{v}_{pcc,q}$ are all essentially bounded. Next, we define 
\begin{equation}
0< \varepsilon_{\omega} < k_{\omega}, \ 0< \varepsilon_d < k_d, \ 0< \varepsilon_q < k_q. 
\end{equation}
Completing the squares in (\ref{eq:dot_V}) yields
\begin{subequations}
\begin{align}
\frac{\dot{V}_\omega}{J_T(\xi_\omega)} &= - \left( k_{\omega} - \varepsilon_{\omega}\right) \chi(\xi_{\omega})^2 + \frac{k_I^2}{2\varepsilon_{\omega}} v_{pcc,q}^2 + \frac{k_p^2}{2\varepsilon_\omega} \dot{v}_{pcc,q}^2, \\ 
\frac{\dot{V}_d}{J_T(\xi_d)} &= - \left( k_d - \varepsilon_d \right) \chi(\xi_d)^2 + \frac{\left( - R I_d + \omega L I_q  \right)^2 + v_{pcc,d}^2}{ 2\varepsilon_d},  \\   
\frac{\dot{V}_q}{J_T(\xi_q)} &= - \left( k_q - \varepsilon_q \right) \chi(\xi_q)^2 + \frac{\left( - R I_q + \omega L I_d  \right)^2 +  v_{pcc,q}^2}{ 2\varepsilon_q}. 
\end{align}
\end{subequations}
Observe that, for all $\left( \xi_{\omega}(0),\xi_d(0),\xi_q(0) \right) \in \mc{O}$ and $t \in [0,t_{\max})$, it holds that $|I_d| < \bar{I}_{d,ref} + \rho_d$ and $|I_q| \leq \bar{I}_{q,ref} + \rho_q $. Furthermore, by Assumption \ref{ass:pcc}, it holds $|M(t)| \leq \bar{M}$ and thus $|\omega(t)| \leq \omega_{nom} + \bar{M} + k_p \norm{v_{pcc,q}}_\infty + \rho_{\omega} < \infty$. Then, there exist constants $\Gamma_{d}, \Gamma_q$ such that 
\begin{subequations}\label{eq:UUB}
\begin{align}
\frac{\dot{V}_d}{J_T(\xi_d)} \leq - \left( k_d - \varepsilon_d \right) \chi(\xi_d)^2 + \frac{\Gamma_d}{ 2\varepsilon_d}  + \frac{1}{2\varepsilon_d} v_{pcc,d}^2 \\ 
\frac{\dot{V}_q}{J_T(\xi_q)} \leq - \left( k_q - \varepsilon_q \right) \chi(\xi_q)^2 + \frac{\Gamma_q}{ 2\varepsilon_q} + \frac{1}{2\varepsilon_q} v_{pcc,q}^2. 
\end{align}
\end{subequations}
for almost all $t \in [0,t_{\max})$. Notice that $J_T(\xi_i) > 0,i \in (\omega,d,q)$ for all $\xi_i \in \mc{O}$. Therefore, $\dot{V}_i < 0 $ when
\begin{subequations}
\begin{align}
\chi(\xi_{\omega})^2 &>  \frac{1}{k_{\omega} - \varepsilon_{\omega}} \left( \frac{k_I^2}{2\varepsilon_{\omega}} \norm{v_{pcc,q}}_{\infty}^2 + \frac{k_p^2}{2\varepsilon_\omega} \norm{\dot{v}_{pcc,q}}_\infty^2 \right) \\ 
& \qquad\coloneqq w_{\omega}\\
\chi(\xi_{d})^2 &> \frac{1}{k_{d} - \varepsilon_{d}} \left( \frac{\Gamma_d}{ 2\varepsilon_d} + \frac{1}{2\varepsilon_d} \norm{v_{pcc,d}}_{\infty}^2 \right) \coloneqq w_{d} \label{eq:V_d_dot}\\
\chi(\xi_{q})^2 &> \frac{1}{k_{q} - \varepsilon_{q}} \left( \frac{\Gamma_q}{ 2\varepsilon_q} + \frac{1}{2\varepsilon_q} \norm{v_{pcc,q}}_{\infty}^2 \right) \coloneqq w_q
\end{align}
\end{subequations} 
Let
\begin{equation}\label{eq:bar_chi}
  \bar{\chi}_i = \max \left\{ \chi(\xi_i(0)), \sqrt{w_i} \right\}, \ i \in \{\omega,d,q \}  
\end{equation}
Notice that $\bar{\chi_i}$ is independent of time. We claim that $|\chi(\xi_i)| \leq \bar{\chi}_i$ holds for all $t \in [0,t_{\max} )$. We proceed by contradiction. Let there exist a time instant $\tau_2 \in [0,t_{\max} )$ such that  $|\chi(\xi_i(\tau_2))| > \bar{\chi}_i$ and, by absolute continuity, a time instant $\tau_1 \in [0,\tau_2)$ such that $|\chi(\xi_i(\tau_1))| = \bar{\chi}_i$. By construction, it holds that $\dot{V}(\nu) < 0$ for almost all $\nu \in (\tau_1,\tau_2]$. Therefore, applying the fundamental theorem of calculus, yields $V_i(\tau_2) - V_i(\tau_1) = \int_{\tau_1}^{\tau_2} \dot{V}_i d \nu < 0$. Hence,  $V_i(\tau_2) < V_i(\tau_1)$ or $|\chi(\xi_i(\tau_2))| < |\chi(\xi_i(\tau_1))| \leq \bar{\chi}_i$, which yields a contradiction. Therefore, $|\chi(\xi_i)| \leq \bar{\chi}_i$ holds for all $t \in [0,t_{\max})$. Utilizing the inverse transformation, and its respective monotonicity properties, the above imply that $|\xi_i| = \left|\tanh\left( \chi (\xi_i) \right) \right| \leq \left|\tanh(\bar{\chi_i})\right| \coloneqq \left|\bar{\xi_i}\right| < 1$ for all $t \in [0,t_{\max})$. Then, the solution of the tracking errors stays in the set $\xi_i \in [-\bar{\xi}_i, \bar{\xi}_i ] \subset (-1,1)$, for all $t \in [0,t_{\max})$ where $\bar{\xi_i}$ is independent of time $t$. Thus, by \cite[Prop C.3.6]{Sontag2013}, we can conclude that $t_{\max} = \infty$, and the set $\mc{N}$ is positive invariant under the solution of the dynamics. 

\emph{\textbf{Practical input-to-state stability}}

Next, we prove the p-ISS property of the tracking errors. Note that, due to the Caratheodory-solution argument, the derivative is defined for \emph{almost all} $t \in [0, \infty)$. This is an important distinction that has to be considered in the following steps in order to extrapolate stability conclusions from the derivative of each $V_i(\cdot)$. Furthermore, observe that $\bar{\chi}_i$ in (\ref{eq:bar_chi}) depends on the initial condition $\xi_i(0)$, which prohibits a direct extension from (\ref{eq:UUB}) to the p-ISS property from Definition \ref{def:pISS}. Indeed, by following norm-based inequalities, one can compute 
\begin{equation}
  |\dot{V}_i| \leq -\left(k_i - \varepsilon_i\right) |\chi(\xi_i)|^2 + \left(|u|^2 + \Gamma_i \right) J_T\left(\bar{\xi}_i\right).
\end{equation}
The above multiplies the norm of the input $u$ with a term associated with $\bar{\xi}_i$, which depends on the initial state of the solution $\xi_i(0)$. Therefore, this path does not lead to the form of Definition \ref{def:pISS}. A second important observation is that, even if we could separate the terms, solving the differential equation would result in an ``almost everywhere" result, due to $\xi(t)$ being understood in Caratheodory terms, \ie $\dot{V}$ is the time derivative of $V$ ``almost everywhere". Therefore, in the following, we demonstrate how to derive to p-ISS results that hold \emph{for all} $\xi(t) \in \mc{O}$ and $t>0$.

%we note that $\norm{v_{pcc,d}} \leq \norm{u}$, $\norm{v_{pcc,q}} \leq \norm{u}$, and  $\norm{\Delta \omega} \leq \norm{u}$ hold
First, considering the d-q axis respective parts. Utilizing these standard inequalities, and focusing on the d-axis for now, we can derive an explicit bound on the offset-disturbance term. First, consider
\begin{equation}
    |\omega| \leq \omega_{nom} + |\Delta \omega| + \rho_{\omega}  
\end{equation}
for all $t \in [0,t_{\max} )$. Hence, the coupling term satisfies
\begin{equation}
  |\Gamma_d|\leq R\bar I_d+L\bar I_q(\omega_{nom}+\rho_\omega)+L\bar I_q|\Delta \omega| ,
\end{equation}
where $\bar{I}_d = I_{d,ref} + \rho_d$ and $ \bar{I}_q = I_{q,ref} + \rho_q$ respectively. Using $(x+y)^2\le 2x^2+2y^2$, $\left|\Delta \omega \right| \leq \norm{u}$, $\left| v_{pcc,d} \right| \leq \norm{u}$, we obtain
\begin{align}
  \frac{\Gamma_d^2+v_{pcc,d}^2}{2\varepsilon_d}
  &\leq \frac{1}{\varepsilon_d}\Big(R\bar I_d+L\bar I_q(\omega_{nom}+\rho_\omega)\Big)^2 \\
  & \qquad
     +\frac{1}{\varepsilon_d}\Big(L^2\bar I_q^2+\tfrac12\Big)\norm{u}^2 \coloneqq \alpha_d + \beta_d \norm{u}^2.
\end{align}
We fix a time $t \geq 0$ and let 
\begin{subequations}
\begin{align}
r =& \sup\limits_{s \in [0,t] } \norm{u(s)} \\ 
\theta_d =& \sqrt{ \frac{2}{k_d - \varepsilon_d } \left( \alpha_d + \beta_d r^2 \right) }.
\end{align}
\end{subequations}
Let $|\chi(\xi_d(s))| \geq \theta_d$ for all $s \in [0,t]$. Then,
\begin{equation}\label{eq:w_d_bound}
  \begin{aligned}
\alpha_d + \beta_d \norm{u}^2 &\leq \frac{k_d - \varepsilon_d}{2} \theta_d^2 \\ 
& \leq \frac{k_d - \varepsilon_d}{2} \chi(\xi_d(s))^2
  \end{aligned}
\end{equation}
Substituting (\ref{eq:w_d_bound}) in (\ref{eq:V_d_dot}), yields, for almost all $s\in [0,t]$,
\begin{equation}\label{eq:v_d_bound} 
\begin{aligned}
  \dot{V}_d &\leq J_T(\xi_d) \left( -\frac{k_d - \varepsilon_d}{2}\chi(\xi(s))^2 \right) \\ 
&\leq   -\frac{k_d - \varepsilon_d}{2}\chi(\xi(s))^2  = - \lambda_d V 
\end{aligned}
\end{equation}
where $\lambda_d = \frac{k_d - \varepsilon_d}{L \rho_d}$. We highlight that the above, due to the Caratheodory structure, states negative definiteness in specific time instants, and cannot be directly expanded to derive conclusions on the actual trajectory $\chi(\xi(t))$. To achieve this, we first define a set of all time instances where the trajectory is inside the $\theta_d$-interval, \ie 
\begin{equation}
  \mc{S} \coloneqq \left\{ s \in [0,t] \st |\chi(\xi_d(s))| \leq \theta_d \right\}
\end{equation}
Now let $\tau \in [0,t]$ be a time instance where the trajectory enters the $\theta_d$-interval. Then, on $[0,\tau)$, it holds $|\chi(\xi_d)| > \theta_d $ and thus (\ref{eq:v_d_bound}) applies. In addition, consider the absolutely continuous function $W(s) = e^{\lambda_d s}V(s)$, with time derivative on almost every $s\in [0, \tau)$
\begin{equation}
\begin{aligned}
  \dot{W} &= \lambda_d e^{\lambda_d s}V(s) + e^{\lambda_d s}\dot{V}(s) \\ 
&\leq  \lambda_d e^{\lambda_d s}V(s) - e^{\lambda_d s} \lambda_d V(s) = 0
\end{aligned}
\end{equation}
Exploiting the absolute continuity of $W(\cdot)$, Lebesgue integration yields $W(s) - W(0) \leq \int_{0}^{s} \dot{W}(\nu)d\nu \leq 0$. Substituting for the explicit expression of $W(\cdot)$ results in 
\begin{equation}
  V(s) \leq e^{-\lambda_d s} V(0)
\end{equation}
for $s \in [0,\tau]$. Note the above holds in the closed interval due to the use of the integral. Substituting for the explicit expression of $V(\cdot)$ yields, 
\begin{equation}
  |\chi(\xi_d(s))| \leq e^{-\frac{\lambda s}{2}} |\chi(\xi_d(0))|, \ s \in [0,\tau).
\end{equation}
For the final step, we prove that the trajectory cannot leave the set $\mc{S}$. We will proceed with a contradiction. To this end, let there exist a time $\tau_2 \in (\tau,t]$ such that $|\chi(\xi_d(\tau_2))| > \theta_d$. By continuity of the solution, there also exists a time $\tau_1 \in [\tau,\tau_2]$ such that $|\chi(\xi_d(\tau_1))| = \theta_d $, and $\tau_1 \leq \tau_2$. For every $s \in (\tau_1,\tau_2]$ $V(\cdot)$ strictly decreases as it the trajectory is outside the set $\mc{S}$. Then, it holds that 
\begin{equation}
  V(\tau_2) - V(\tau_1) = \int_{\tau_1}^{\tau^2} \dot{V} d\nu < 0  
\end{equation}
which implies $V(\tau_2) < V(\tau_1) \leq \frac{\rho_d L}{2} \theta_d^2$. Substituting yields $|\chi(\xi_d(\tau_2))| < \theta_d$, which leads to a contradiction. Therefore, the trajectory enters the $\theta_d$-interval at some time $\tau \in [0,t]$ and never leaves. Therefore, at $s=t$, and any $t>0$, it holds that
\begin{equation}
  |\chi(\xi_d(t))| \leq \max \left\{ e^{ -\frac{\lambda_d t}{2} } \left|\chi(\xi_d(0)) \right|, \theta_d   \right\}
\end{equation}
Similar conclusions can be derived for the $q$ and $\omega$ directions. In fact,  $V_{\omega}$ contains no additional terms and thus the respective offset parameter satisfies $\alpha_{\omega} = 0$. Furthermore, we can write use the property $\sqrt{x+y} \leq \sqrt{x} + \sqrt{y}$ to bound each $\theta_i$ as $\theta_i \leq \tilde{\alpha}_i + \tilde{\beta}_i r$. Then, summing the results for each trajectory, and using $|\chi(\xi)| \leq \sum_i |\chi(\xi_i)|$, $\max\{|x|,|y|\} \leq |x| + |y|$, yields 
\begin{equation}\label{eq:ISS_pract_v}
  \left|\chi\left(\xi(t)\right)\right| \leq 3 e^{-\lambda t } \sum_i \left|\chi(\xi(0))\right| + \norm{u}\sum_i \tilde{\beta}_i + \sum_i \tilde{\alpha}_i 
\end{equation}
with $\lambda = \min_i \{\lambda_i\}$. Then,  the coefficients of (\ref{eq:ISS_pract_v}) are independent from the error states, initial conditions and/or the external input $u$, which allows us to conclude that, the normalized tracking errors $\xi_i$ are practically input-to-state-stable w.r.t. $u(t)$. This concludes the proof.
\end{proof}
\begin{corollary}\label{eq:cor_current_limitation}
If there exist positive constants $I_{ub,d} > 0, \ I_{ub,q}>0$ such that, it holds $|I_{d,ref}| \leq I_{ub,d}, \ |I_{q,ref}| \leq I_{ub,q}$, then, the proposed control law (\ref{eq:control_1}) ensures current-limitation $|I_d(t)| \leq I_{ub,d} + \rho_d, |I_d(t)| \leq I_{ub,q} + \rho_q$.
\end{corollary}
Considering Assumption \ref{ass:pcc}, saturating the reference currents is a method to satisfy Cor. \ref{eq:cor_current_limitation} and ensure state constraints both during transient and steady state performance.

\section{Simulation Results}\label{sec:Sims}

\begin{figure}
	\centering
	\subfloat[Voltage at PCC]{%
		\includegraphics[width=0.8\linewidth]{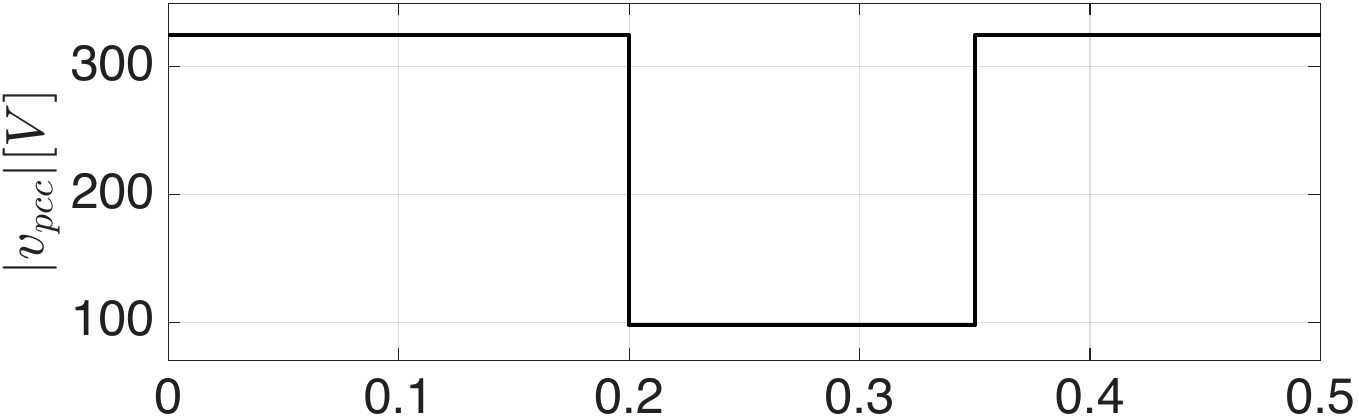}
	}
	\\
	\subfloat[Current response comparison]{%
		\includegraphics[width=0.8\linewidth]{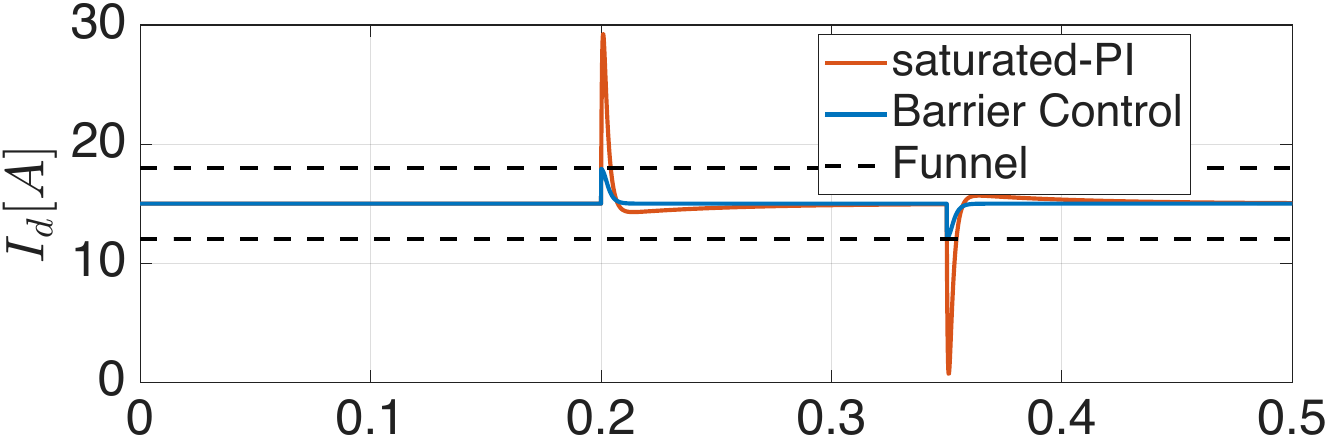}
	}
	\\
	\subfloat[Normalized error and funnel]{%
		\includegraphics[width=0.8\linewidth]{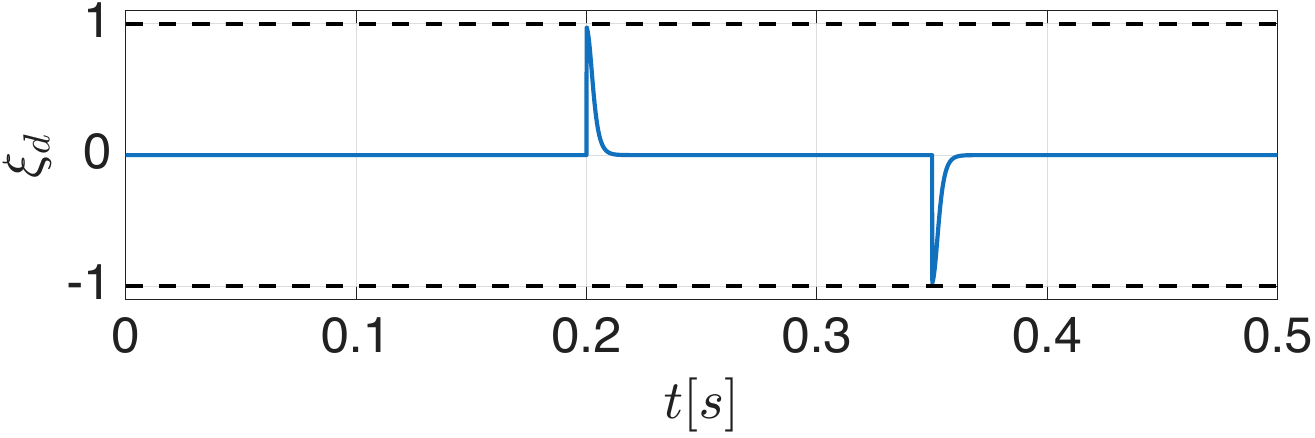}
	}
	\caption{Comparison between the conventional saturated-PI and the proposed Barrier Control during a swift voltage sag at PCC.}
	\label{fig:voltage_sag}
\end{figure}

\begin{figure}
	\centering
	\subfloat[Frequency response]{%
		\includegraphics[width=0.8\linewidth]{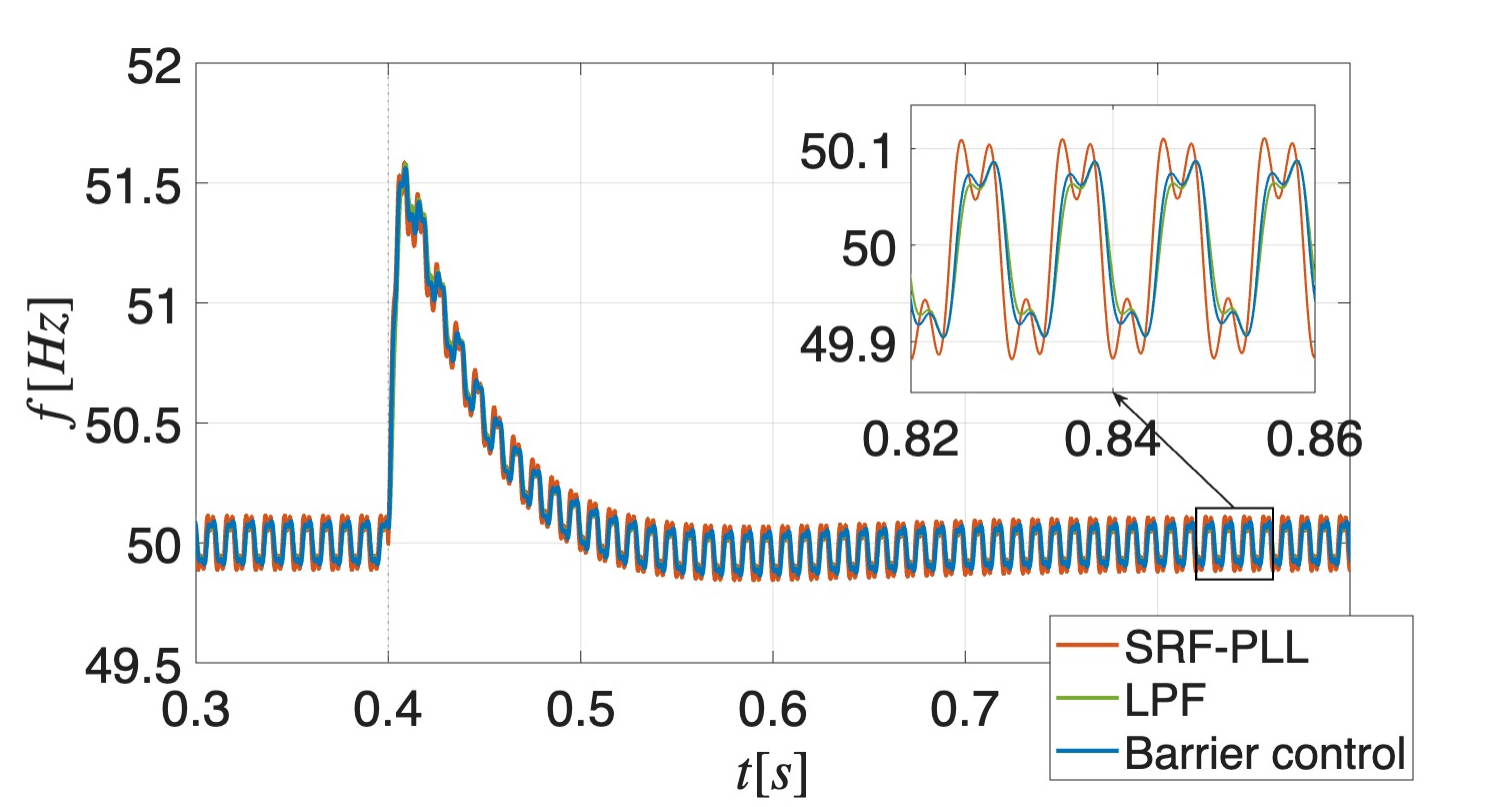}
	}
	\\
	\subfloat[Normalized Frequency response]{%
		\includegraphics[width=0.8\linewidth]{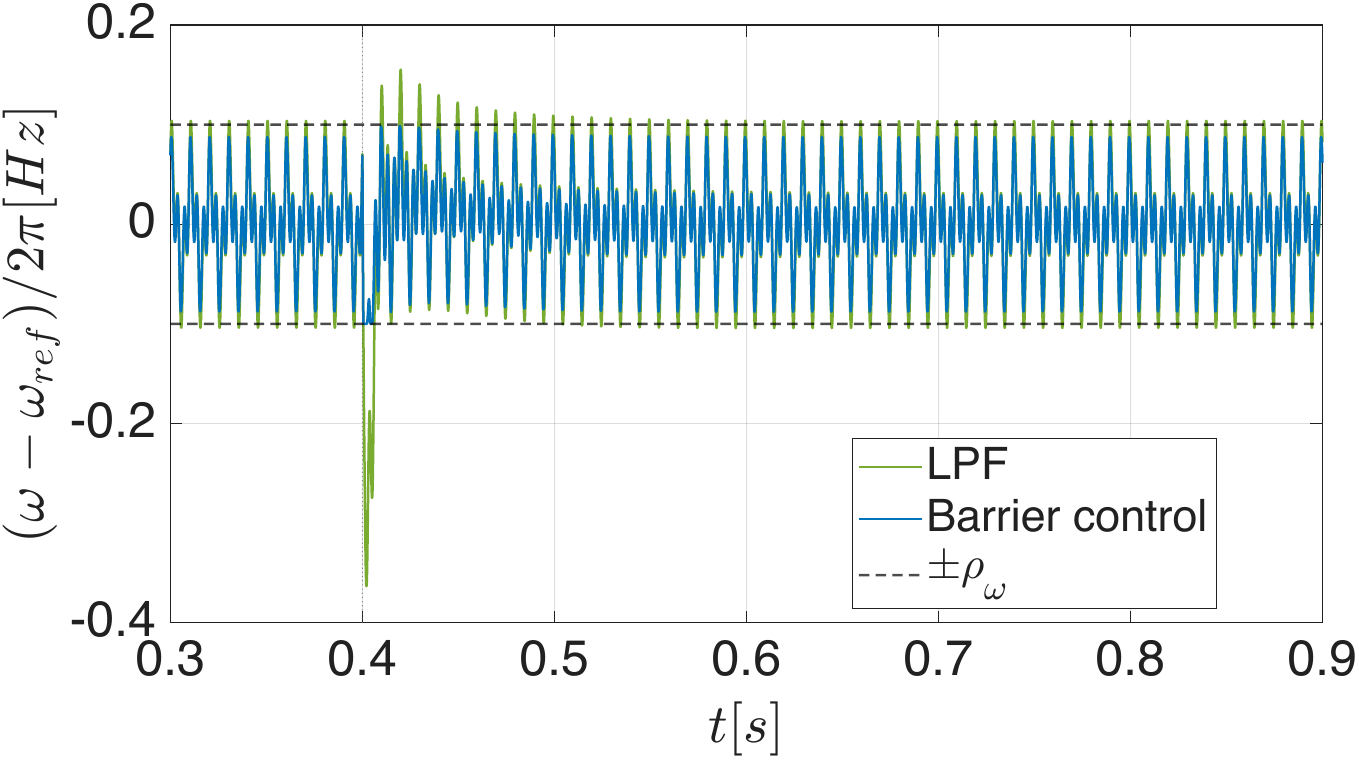}
	}
	\\
	\subfloat[Angle phase response under $20^{\circ}$ grid angle step change]{%
		\includegraphics[width=0.8\linewidth]{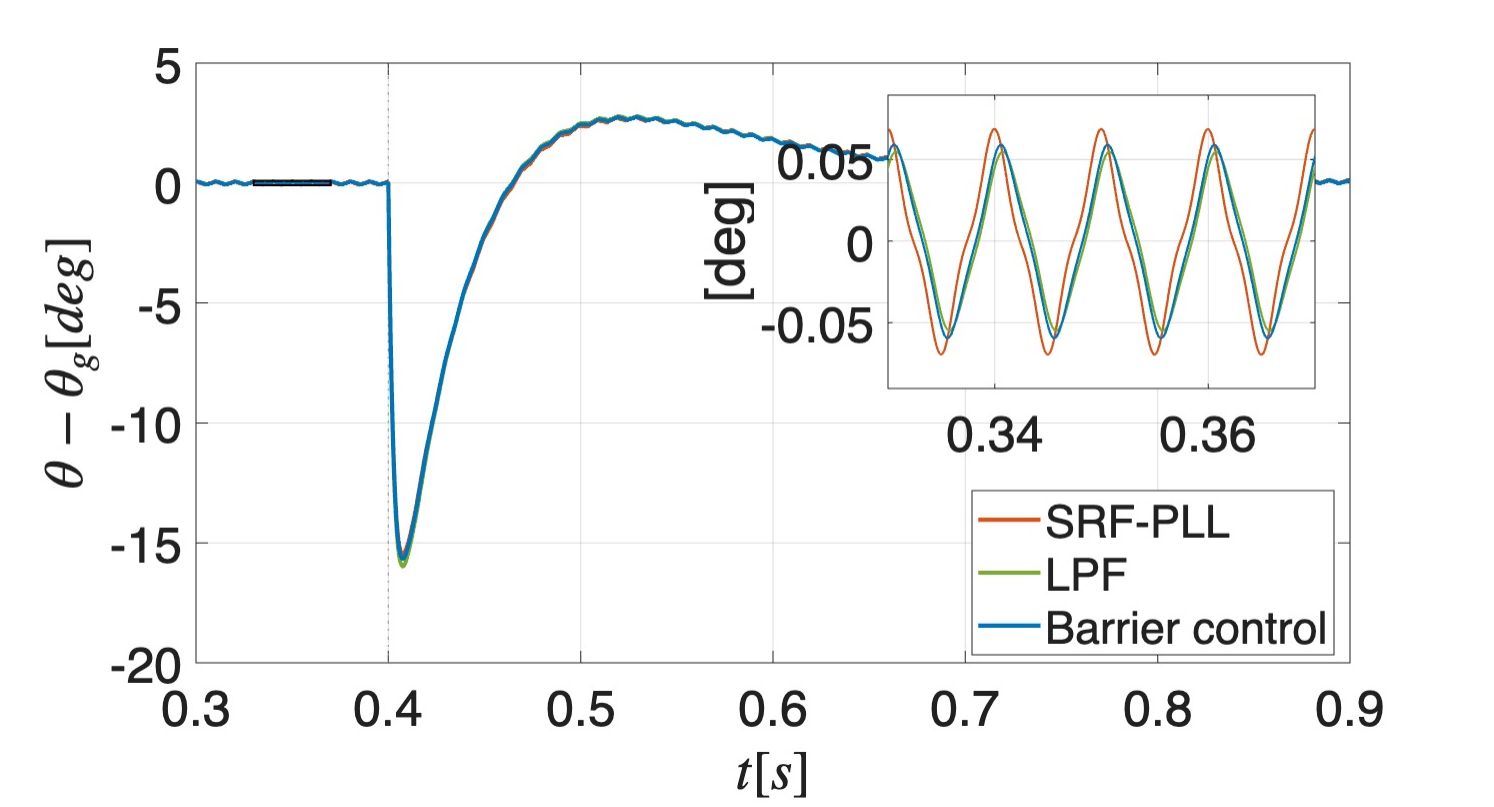}
	}
	\caption{Comparison between SRF-PLL, SRF-PLL under low-pass fitler, and proposed Barrier Control under sudden grid phase shift and PCC voltage harmonics.}
	\label{fig:phase_shift}
\end{figure}

To illustrate the theoretic properties of the proposed Barrier Controller, we perform two different simulation scenarios. Initially, we compare the proposed control scheme with the conventional saturated-PI controller during a sudden voltage sag, \eg during a fault in the transmission lines. The results are illustrated in Fig.~\ref{fig:voltage_sag}, where we simulate a voltage sag of $200 V$ at time $t=0.2s$, which is recovered at time $t=0.35s$. The proposed Barrier Controller successfully deals with this event, maintaining the current $I_d(t)$ within the designed funnel, while the conventional control scheme provides no guarantees during transient performance.

The second simulation scenario tests the robustness against sudden shifts of the grid angle and during the presence of harmonic oscillations in the PCC voltage. We compare three synchronization schemes; a synchronous-reference-frame PLL (SRF-PLL) with $\omega = \omega_{ref}$, an SRF-PLL filtered through a low-pass filter (LPF) with $\dot{\omega} = (\omega-\omega_{ref})/\tau_f$ and $\tau_f = k_{\omega}/\rho_{\omega}$, and the proposed Barrier Controller. All tested schemes use the same tuning parameters and the low pass filter inherits the same tuning as the Barrier Controller. Initially, we produce a disturbance on the q-axis of the PCC voltage with a sinusoidal signal subject to persistent harmonic ripples $100 Hz$ and $300 Hz$ respectively. As expected, due to the lack of dynamic components, the SRF-PLL produces worse tracking performance compared to the other two approaches. Then, at time $t=0.4s$, the grid angle $\theta_g$ shifts by $20^\circ$, triggering a transient in the frequency response of each system. It can be seen that the proposed Barrier Control scheme enforces boundedness of the tracking error within the prescribed funnel, even during the fault. Contrary, the SRF-PLL with a LPF undergoes a big overshoot, violating the limit by 0.3 Hz, before reaching steady state.In real-world scenarios this violation can trigger disconnections of generation units and compromise overall power grid stability.

\section{Conclusions}\label{sec:Concl}

This paper proposed a Barrier Control scheme for GFL inverters, that enforces simultaneous current and frequency limitation. The system is modelled by considering unknown local bus dynamics, allowing the generalization to cases with unknown neighbouring unit current injections and grid faults. It was analytically shown that the proposed control scheme guarantees a-priori boundedness of state trajectories within prescribed funnel sets, while the tracking errors are practically ISS w.r.t. both the PCC voltage and the respective variations. The simulation results compared the approach with the conventional saturated-PI/SRF-PLL controller, demonstrating superior performance and guaranteed boundedness during faults. Future research directions aim to incorporate the outer control loops in the closed-loop system analysis and incorporating the grid strength in the stability analysis.

\bibliographystyle{IEEEtran}
%\bibliography{/Users/grigoris/Documents/zotero/library}
\bibliography{library}

\end{document}

%% file: plots/VSC_3_phase.tikz
\begin{tikzpicture}[>=Stealth, every node/.style={font=\Large}]

  % Inverter block 
\node[draw, minimum width=2cm, minimum height=2.5cm] (inv) at (0,0) {};
\draw (0.2,0) node[npn, bodydiode] (Q) {};

% Output wire
\draw (inv.east) --++ (0.5,0)  to[R,l=$R$] ++ (1.5,0) to[L,l=$L$] ++ (1.5,0) coordinate(a1);

% Current arrow label
\draw[->] (2.5,0.8) -- (3.5,0.8) node[midway,above] {$I$};

\node at (0,1.6) {VSC};

\draw (-1,-1) --++ (-1,0) --++ (0,0.5) to [C,l^=$v_{\ts{dc}}$] ++(0,0.8) --++(0,0.5) --++ (1,0);

%=== node 2
\node[draw, minimum width=2cm, minimum height=2.5cm, gray] (inv2) at (0,4) {};
\draw (0.2,4) node[npn, bodydiode,color= gray] (Q) {};

% Output wire
\draw[gray] (inv2.east) --++ (0.5,0)  to[R,l=$R_j$,color= gray] ++ (1.5,0) to[L,l=$L_j$,color= gray] ++ (1.5,0) coordinate(a1_2);

% Current arrow label
\draw[gray,->] (2.5,4.8) -- (3.5,4.8) node[midway,above] {$I_j$};

\node[gray] at (0,5.5) {Unknown VSC j};

\draw[gray] (-1,3) --++ (-1,0) --++ (0,0.5) to [C,l^=$v_{\ts{dc,j}}$] ++(0,0.8) --++(0,0.5) --++ (1,0);

\draw[gray] (a1_2) -- (6,4);

%=== node 3
\node[draw, minimum width=2cm, minimum height=2.5cm,gray] (inv3) at (0,-4) {};
\draw (0.2,-4) node[npn, bodydiode,color= gray] (Q) {};

% Output wire
\draw[gray] (inv3.east) --++ (0.5,0)  to[R,l=$R_k$,color= gray] ++ (1.5,0) to[L,l=$L_f$,color= gray] ++ (1.5,0) coordinate(a1_3);

% Current arrow label
\draw[gray,->] (2.5,-3.2) -- (3.5,-3.2) node[midway,above] {$I_k$};
\node[gray] at (0,-2.5) {Unknown VSC k};

\draw[gray] (-1,-5) --++ (-1,0) --++ (0,0.5) to [C,l^=$v_{\ts{dc,k}}$] ++(0,0.8) --++(0,0.5) --++ (1,0);

\draw[gray] (a1_3) -- (6,-4);

\node at (3,2.5) {\Huge $\vdots$};
\node at (3,-1.5) {\Huge $\vdots$};

% PCC node
\node (pcc) at (5,0) {};
\draw[line width=1mm] (6,4.5) -- (6,-4.5);
\node at (6,5) {\LARGE PCC};

\draw (a1) --++ (1,0) coordinate(a2); 

% Grid impedance (boxed dashed)
%\draw[dashed] (5.5,1) rectangle (9.5,-1);
%\node at (7.5,-1.4) {Weak Grid};
\draw (a2) --++(2,0) coordinate(a3);
\node at (8.5,0) {\Huge $\dots$};
\draw (9.3,0) --++(1,0) coordinate(a4);

%\draw (a3+(1,0)) --++ (1,0) coordinate(a4);
%\draw (a2) to[R,l=$R_g$] ++ (3,0) coordinate(a3);
%\draw (a3) to[L,l=$L_g$] ++ (1,0) coordinate(a4);
\draw (a4) to[sV,l=$E \angle\theta_g$] ++ (0,-1.5) to[short] ++(0,-0.5) node[ground]{};

\end{tikzpicture}